\documentclass[10pt, aps,prc,twocolumn,superscriptaddress,preprintnumbers,
amsmath, 
floatfix,
longbibliography,
nofootinbib
]{revtex4-1}
\usepackage[T1]{fontenc}
\usepackage[utf8x]{inputenc} 
\usepackage{adjustbox}          % Used to adjust figure frames
\usepackage[caption=false]{subfig}
\usepackage{url}
\usepackage{color}
\usepackage{float}
\usepackage[pdftex,colorlinks=true, linkcolor = blue, citecolor=blue,urlcolor=blue, bookmarksnumbered=true, bookmarksopen=true]{hyperref}
\usepackage{longtable}
\usepackage{amsfonts}
\usepackage{dsfont}
\usepackage{wrapfig,bm} 
\usepackage[normalem]{ulem}
\usepackage{MnSymbol}

\newcommand{\baa}{\begin{align}}
\newcommand{\eaa}{\end{align}}
\newcommand{\beq}{\begin{equation}}
\newcommand{\eeq}{\end{equation}}
\newcommand{\bea}{\begin{eqnarray}}
\newcommand{\eea}{\end{eqnarray}}
\newcommand{\Tr}{\textrm{Tr}}

\begin{document}

\title{The Road towards a Microscopic Description of the Emergence and of the Evolution of a Compound Nucleus}
  
\author{Aurel Bulgac}
\email{bulgac@uw.edu}
\affiliation{Department of Physics,  University of Washington, Seattle, Washington 98195--1560, USA}

\date{\today}

\begin{abstract}

The concept of a compound nucleus (CN) was introduced by Niels Bohr in 1936, inspired by the experimental results reported by Fermi and his collaborators in 1934. A quantum-microscopic framework for describing this remarkable quantum object has never been formulated and developed to the point of yielding verifiable predictions, particularly for heavy nuclei (apart from recent developments presented on various occasions in 2026 and now available in print). Here, I focus mainly on challenges that remain to be addressed and have not been considered so far. Achieving a full microscopic description of this nuclear quantum object remains an important goal and will require significant effort, which is nevertheless within reach. Resolving these challenges will lead to a microscopic understanding of the mechanisms by which elements closer to the neutron drip line are formed, and perhaps even of whether elements beyond $Z=118$ exist. The quantum complexity of the CN has striking similarities to that found in chemical reactions, classical and quantum turbulence, and Anderson localization. 

\end{abstract} 

\preprint{NT@UW-26-27}

\maketitle  

%\clearpage
%\newpage
%\mbox{~}
%\clearpage
%\newpage

A quantum-microscopic framework for compound nuclear reactions was developed and implemented in two recent papers~\cite{Bulgac:2024d,Kafker:2026}, 
and was applied to describe major aspects of the multinucleon-transfer (MNT) reaction $^{48}$Ca+$^{208}$Pb near the Coulomb barrier. This is a typical 
combination of reaction partners used in experiments to create transuranium elements~\cite{Loveland:2013,Khuyagbaatar:2014,Hinde:2021,Saamark-Roth:2021,Gates:2024,Godbey:2025}. 
The most important result of this recent study~\cite{Kafker:2026} was the emergence of an unexpectedly long-lived CN. This system evolved from an initially 
relatively simple nuclear system into one whose complexity increased by a factor of approximately ${\cal O}(10^3)$ in a relatively short time.  
Here, in contrast to the results reported in Refs.~\cite{Bulgac:2024d,Kafker:2026} and presented on various occasions in 2026, I discuss several critical 
requirements and goals for achieving a genuinely microscopic quantum framework for the CN. These goals have not been discussed previously in the literature, 
beginning with N. Bohr's well-known paper~\cite{Bohr:1936,Bohr:1936a} 
or in any relatively recent theoretical reviews~\cite{Escher:2012,Escher:2014}.  

Only two years after Chadwick~\cite{Chadwick:1932} discovered the neutron, Fermi, Amaldi, D'Agostino, Rasetti, and Segr\'e~\cite{Fermi:1934a} bombarded 90 nuclei with 
neutrons. They observed that a neutron was most likely captured by the target nucleus, typically followed by the emission of a $\gamma$ ray. Fermi {\it et al.} arrived 
at the remarkable conclusion that  ``{\it In order to maintain the capture hypothesis, one must then either admit that 
%the probability of 
%emission of a $\gamma$-quantum (or of an equivalent process, as, for example, the formation of 
%an electron-positron pair) would be much larger than is generally assumed; or that, 
{ ...for reasons that
cannot be understood in the present theory, a nucleus could remain for at least $10^{-16}$ seconds 
in an energy state high enough to permit the emission of a neutron}.}''
\footnote{{\it It is of great advantage to the student of any subject to read the original memoirs on that subject, for science 
is always most completely assimilated when it is in the nascent state.} James C. Maxwell}

The observations made by Enrico Fermi and collaborators~\cite{Fermi:1934a}, see also Refs.~\cite{Fermi:1935b,Bethe:1935}, compelled 
Niels Bohr~\cite{Bohr:1936} to suggest that ``{\it The phenomena of neutron capture thus 
force us to assume that a collision between a high-speed neutron and a heavy nucleus will in the first place 
result in the formation of a compound system of remarkable stability.}'' Bohr further 
conjectured that  ``{\it The possible later breaking up of this intermediate system by the ejection 
of a material particle, or its passing with emission of radiation to a final stable state, must in fact 
be considered as separate competing processes which have no immediate connexion with the first stage of the encounter.}''
In the current literature, this last aspect is usually referred to as the loss of memory of the initial state upon CN formation.

N. Bohr~\cite{Bohr:1936,Bohr:1936a} agreed in spirit with the conclusion of \textcite{Fermi:1934a} and stated:  
``{\it {At the moment it is scarcely possible to form a detailed picture of such processes}}'' 
and later continued that ``{\it{we must in fact assume that the excitation will correspond to some quantised (?)
collective type of motion of all the nuclear particles.}}''  
This assessment, made more than 90 years ago by Fermi {\it et al.} and subsequently by N. Bohr, has never led to a practical, implementable quantum-microscopic 
framework for describing the emergence and evolution of the CN or the conditions under which one forms. The properties of the CN also still lack a detailed quantum-microscopic description.

In 1950 Ghoshal~\cite{Ghoshal:1950}, a graduate student of Segr\'e at Berkeley, provided the first experimental evidence that, in two reactions $^{60}$Ni($\alpha, n$) and $^{63}$Cu($p, n$) 
leading to the same CN $^{63}$Cu, the memory of the identities of the initial reaction partners is indeed lost, to a reasonable degree of accuracy.   

In practice, the evaporation-residue cross section for a CN is described by the phenomenological equation~\cite{Loveland:2013,Hinde:2021,Godbey:2025} 
\begin{align}
\sigma_{EVR} = \sum_{J=0}^{J_\text{max}} \sigma_\text{cap}(E_\text{CoM},J)P_\text{CN}(E^*,J)W_\text{sur}(E^*,J), \label{eq:1}
\end{align}
where the CN formation probability $P_\text{CN}$ is phenomenological and varies widely.
A similar formula was used in Refs.~\cite{Escher:2012,Escher:2014}, where the last two factors 
in the above equation were folded into a single quantity.  

Although many experiments have provided evidence for nuclear reactions proceeding through CN formation, there has been little 
concrete progress in developing a quantum-microscopic description of the emergence and evolution of the CN, particularly for heavy nuclei.
An AI-guided literature search that I conducted using OpenAI, Anthropic, and other AI agents consistently returned essentially the same list of theoretical tools available to date:

({\it a}) The Feshbach projection-operator formalism is considered the most microscopically justified approach. 
However, it is extremely difficult to implement, with the exception of very light nuclear systems~\cite{Feshbach:1958,Feshbach:1962}.  
 
 ({\it b}) Random matrix theory (RMT) introduced by  Wigner and 
 Dyson~\cite{Mehta:1991,Ericson:1960,Ericson:1963,Moldauer:1961,Moldauer:1964,Weidenmuller:2009,Zelevinsky:2019} 
 is related to the appearance of quantum chaos, observed in various quantum systems. 
 However, RMT is not system-specific; its success lies in revealing generic quantum-chaotic properties when the many-body level density is very high. 
 It cannot provide quantitative predictions for a specific reaction, e.g. for the MNT reaction studied in Ref.~\cite{Kafker:2026}.  
 
 ({\it c}) The doorway-state and multistep-compound theories, which share similarities with the Feshbach projection-operator formalism, 
 were proposed by several authors~\cite{Feshbach:1967,Feshbach:1980,Adhikari:1983}. 
 Implementations routinely rely on phenomenological or model assumptions, which do not always agree with experiment~\cite{Demetriou:1996}.  
 
 ({\it d}) Shell-model or configuration-interaction (CI) methods in the continuum are, in principle, under numerical control if the interactions are known. However, they have not yet been implemented for medium and heavy nuclei at CN energies, where the number of relevant many-body states is very large—of the order of ${\cal O}(10^{4...6})$/MeV~\cite{Michel:2008}. 

({\it e}) Time-dependent Hartree-Fock (TDHF) and time-dependent density functional theory (TDDFT), typically including pairing correlations, 
are often unjustifiably invoked as potential microscopic frameworks for describing a CN~\cite{Hinde:2021,Simenel:2025,Simenel:2025a,Godbey:2025}.  
Since in TDHF or in TDDFT the time-dependent many-body wave function is always a (generalized) Slater determinant, the predicted many-body 
wave function of the CN corresponding to an energy region with extremely small level spacings, in either the ground state or the first isomeric 
state~\cite{Abdurrahman:2026a} in heavy nuclei, never reaches the degree of complexity envisioned by N. Bohr~\cite{Bohr:1936,Bohr:1936a}.  

Thus far, no theoretical framework has shown how to describe the quantum complexity of the CN envisioned by N. Bohr~\cite{Bohr:1936}, or how to define an appropriate measure of CN complexity, such as entanglement entropy. This final complexity was demonstrated in Ref.~\cite{Kafker:2026}, where the quantum evolution began from a relatively simple initial state. The list of open questions is long, and more will emerge over time. An initial list follows:

{\it I}) What is the excitation-energy window in which a CN can form for a given combination of reaction partners?

{\it II}) If the CN nucleus is formed at a given excitation energy in the reaction A+B, will the same CN always be formed 
in a different reaction C+D?  Consider the potential reactions $^{48}$Ca+$^{208}$Pb and $^{128}$Sn+$^{128}$Te. 
The first involves a light nucleus striking a heavy nucleus, whereas the second involves two medium-sized nuclei. 
Both lead to the same CN, with $Z=102$ and $A=256$. This apparently ``obvious'' conclusion needs to be verified.

{\it III})  N. Bohr~\cite{Bohr:1936} implicitly assumed that a CN reaches statistical equilibrium.
Can one predict when the CN thermalization or equilibration time is shorter than its decay time? 
The CN lifetime or thermalization time is an equilibration time scale of  an isolated quantum object.
Bohr~\cite{Bohr:1936,Bohr:1936a} related the loss of memory to the fact that 
the final CN quantum wave function lives in an excitation energy region where the energy level density is extremely high. 
Quantitatively, this should correspond to an energy uncertainty of the incident projectile energy larger than the average level 
separation between CN energy levels. A CN state cannot be an exact eigenstate of the system, since the CN is only one 
stage of a genuine time-dependent and  nonequilibrium process of an isolated quantum system. 
Thus, CN formation is not guaranteed in every reaction; some reactions may proceed through a ``partially formed CN state.''  A CN microscopic quantum framework should 
be able to predict when this happens and how. 

{\it IV})  The time-dependent many-body Schr\"odinger equation is time-reversal invariant (in the absence of T- or CP-violating interactions), 
so the memory of the initial state can never be strictly lost. 
As in the classical Boltzmann equation, a well-defined type of entropy increases with time in quantum systems, and ``the arrow of time emerges.'' 

N. Bohr~\cite{Bohr:1936,Bethe:1937b} presented rather compelling qualitative arguments 
why the success of the mean-field framework based on the existence of fermionic orbitals, 
which was so successful in describing the electronic structure of atoms and the low-energy levels of nuclei, was expected to fail for nuclei 
(particularly for heavy nuclei), since
``{\it we should therefore expect that the distance between neighbouring
levels would become very much smaller for the high excitation concerned 
in neutron collisions than in the ordinary $\gamma$-ray levels where we 
have probably to do with states of collective motions of the most simple types.}''

These aspects raise a deep question: What is the nature of ``quantum complexity,'' and how should it be evaluated? 
The term has become widespread in the literature, but it does not always carry the same meaning. In any reaction that produces a CN, 
the initial state consists of two reaction partners in their ground states, approaching each other from an infinite separation with well-defined momenta. 
In this case, the ``quantum information'' of the system, as defined in quantum information science~\cite{Neumann:1929,Neumann:2010,Shannon:1949,Watrous:2018}, 
becomes meaningless, since for any solution of the time-dependent Schr\"odinger equation (assuming zero initial nuclear spins)~\footnote{AI suggested 
answers: 1) entanglement entropy, 2) Schmidt rank across a bipartition, 3) operator complexity, 4) participation ratio, 5) Krylov complexity, 
6) scrambling, 7) thermalization, 8) chaos, 9) information spreading, 10) emergence of statistical behavior, 
11) computational complexity of simulating quantum systems on classical versus quantum computers.}
\begin{equation}
S(t) = -\Tr \left [ \langle \Psi (t ) | \Psi(t ) \rangle  \ln \left (\langle \Psi(t ) | \Psi(t) \rangle\right ) \right ]\equiv 0.
\end{equation}

As has long been known, an initial state consisting of a small sum of (generalized) Slater determinants evolves under 
the time-dependent many-body Schr\"odinger equation into a very large superposition of many (generalized) Slater determinants, 
as was also observed recently in the reaction $^{48}$Ca+$^{208}$Pb~\cite{Kafker:2026}.
A meaningful definition of the time-dependent complexity or entanglement entropy of a many-body wave function $\Psi(t)$ 
can be based on the notion of natural orbitals or canonical single-quasiparticle wave functions~\cite{Lowdin:1956,Lowdin:1956a,Coleman:1963,Coleman:1963a,
Bardeen:1957,Bogoliubov:1958,Valatin:1958,Gennes:1999,Ring:2004,Bulgac:2023},
\begin{align}
&S(t) = - g\sumint_k n_k(t)\ln n_k(t) 
- g\sumint_k  [1-n_k(t)]\ln[1-n_k(t)],\nonumber \\
&n(\xi,\zeta|t) = \langle \Psi(t)|\psi^\dagger(\zeta)\psi(\xi)|\Psi(t)\rangle,  \nonumber\\
&\int d\zeta \, n(\xi,\zeta|t)\phi_k(\zeta|t) = n_k(t)\phi_k(\xi|t),\quad 0\le n_k(t)\le 1,\nonumber \\ 
& \sumint_\xi \phi_k^*(\xi|t) \phi_l(\xi|t)=\delta_{kl}, \quad N = \sumint_k n_k(t), \nonumber
\end{align}
Here, $t$ is time, $N$ is the total particle number, and $(\xi,\zeta)$ denote fermion spin, isospin, and spatial coordinates; 
$\psi^\dagger(\zeta)$ and $\psi(\xi)$ are creation and annihilation operators, respectively, and $g$ is the spin-isospin degeneracy. 
Such a characterization of quantum complexity is meaningful because TDDFT provides, in principle, an accurate description of the time-dependent number 
density of a strongly interacting many-body system~\cite{Hohenberg:1964,Kohn:1965,Gross:1984,Dreizler:1990lr,Gross:2006,Gross:2012,Bulgac:2019}.
In the time-dependent enhanced generator coordinate method (TDeGCM), 
a different measure of quantum complexity⠀" the inverse participation ratio (IPR)⠀" increases dramatically in the collision  $^{48}$Ca+$^{208}$Pb by a factor 
${\cal O}(10^{3})$ in Ref.~\cite{Kafker:2026}.   With the inclusion of impact parameters $b<5$ fm, finer time sampling along the TDHF 
trajectory ($\delta \tau$), and finer discretization of the azimuthal angle, this amplification factor of the many-body wave 
function complexity will likely increase to  ${\cal O} (10^{4\ldots 5})$. The time-dependent IPR approximately counts the number 
of (generalized) Slater determinants contributing to the many-body wave function. 
$S(t)$ provides a measure of quantum complexity qualitatively similar to the IPR. The IPR, however, is much easier to evaluate 
than $S(t)$, although it depends on the many-body basis used~\cite{Kafker:2026}.  

The emergence of complexity in a CN, as envisioned by N. Bohr~\cite{Bohr:1936} (although he never used this term), 
has striking similarities to a nearly equally old problem in classical physics: the direct energy cascade in classical fluid turbulence~\cite{Yeung:2025}.
{The size of the direct numerical simulation (DNS) performed in Ref.~\cite{Kafker:2026} is a mere 
factor of $\approx 3.3$ smaller than the largest fluid DNS ever performed~\cite{Yeung:2025} 
for classical turbulence, envisioned by Richardson~\cite{Richardson:1922} and first described theoretically by Kolmogorov in 
1941~\cite{Kolmogorov:1941,Kolmogorov:1941a,Falkovich:2025}. In classical turbulence an energy perturbation at large length scales 
evolves into energy fluctuations up to molecular sizes~\cite{Bandak:2024}, and the dynamics at intermediate 
scales has a self-similar character, strikingly similar to what TDeGCM revealed about the emergence and evolution of complexity in the CN~\cite{Kafker:2026}. }

The existence of very long CN lifetimes has surprising similarities also with the phenomenon of localization, 
first described by \textcite{Anderson:1958a} 68 years ago, when diffusion or electrical conductivity is physically 
stalled. There is a connection between the TDeGCM formulation and the Feynman path integral~\cite{Feynman:1948}  
discussed in Ref.~\cite{Bulgac:2024d}, which can be interpreted as the propagation of a ``wave'' through a random 
medium or alternatively as Anderson localization~\cite{Anderson:1958a}. In TDeGCM, the separation of the reaction partners in $^{48}$Ca+$^{208}$Pb 
is unexpectedly arrested after about $10^{-20}$ sec., even though all the TDHF ``many-body basis states'' are ``delocalized,'' as in diffusion through disordered media. 

{\it V})  The range of interesting questions to address in the near future was not discussed in previous studies of the CN, 
mainly because no practical, implementable quantum-microscopic framework was available. 
The initial generator coordinate method (GCM) basis introduced by Wheeler and collaborators~\cite{Hill:1953,Griffin:1957} 
involved mixing adiabatic nuclear shapes at fixed deformations, as suggested in the landmark paper by \textcite{Meitner:1939} and in
the follow-up paper by \textcite{Bohr:1939}. This approach has been used ever since in both static and time-dependent GCM treatments. 
Three decades later \textcite{Reinhard:1983} realized that the mixing of adiabatic nuclear shapes is inadequate in heavy-ion reactions, and thus  by default 
also in fission. Reinhard {\it et al.} introduced a mixing of TDHF trajectories instead. However, all the trajectories started and were mixed at exactly the same time. 
This prescription was followed more recently in the literature, with underwhelming results, by a number of authors~\cite{Regnier:2019,Hasegawa:2020,Marevic:2023,
Marevic:2024,Li:2023,Li:2024,Li:2025}; see the detailed discussion in Ref.~\cite{Bulgac:2024d}. 
The TDeGCM introduced in Ref.~\cite{Bulgac:2024d} and implemented in Ref.~\cite{Kafker:2026} is qualitatively
 superior to earlier GCM approaches. It constructs the time-dependent many-body wave function using a basis of (generalized) 
 Slater determinants that is orders of magnitude richer than those used previously, in an approach comparable to a large basis in continuum CI. 

The specific implementation described in Ref.~\cite{Kafker:2026} is by no means unique, and there are many possible ways to improve the initially proposed basis set. Ref.~\cite{Bulgac:2024d} offers some suggestions; pursuing them would be an interesting direction for further developing TDeGCM.

Several other promising directions merit consideration. The aim is always to construct an optimal basis set that describes the physical properties of the quantum system accurately enough.
  
\begin{enumerate} 

\item An immediate direction is to incorporate dynamic pairing correlations in both the $T=1$ and $T=0$ isospin channels~\cite{Bulgac:2022}. Proton-neutron pairing is likely to be particularly important dynamically: the nucleon-nucleon interaction is stronger in the $T=0$ channel than in the $T=1$ channel, and there are more $pn$ pair interactions than $pp$ or $nn$ pair interactions. Including these correlations could significantly enlarge the eGCM basis of physically relevant many-body states. An open question is whether $l=1$ pairing can also play a significant role. 

\item TDDFT trajectories are likely the best option because they naturally incorporate time-dependent mean-field dynamics.
Because the TDDFT Hamiltonian need not be the same as the Hamiltonian used in a static or time-dependent CI calculation, TDDFT trajectories incorporating stochastic time-dependent mean-field fluctuations—introduced at the quantum level in a manner analogous to a classical Langevin equation~\cite{Bulgac:2019d}—could provide a considerably richer set of many-body basis states in eGCM.

\item On a similar note, it is now well established that even magic nuclei are ``less magic'' than long believed. In particular, because of the relatively strong nuclear spin-orbit interaction, reflection-asymmetric shapes are quite prevalent in nuclei~\cite{Butler:1996}. Recent work has shown that such shapes have significant weight in the ground states of even magic nuclei~\cite{Poves:2020,Henderson:2025}, and that simple mean-field treatments of their ground and low-lying excited states are significantly affected by reflection-asymmetric mean-field fluctuations. The results of the recent eGCM treatment of the reaction $^{48}$Ca + $^{208}$Pb in Ref.~\cite{Kafker:2026} are also likely to be affected by even- and odd-parity stochastic nuclear mean-field fluctuations in the initial states of the reaction partners.

\end{enumerate}

{\it VI}) In the immediate future, the most natural direction to pursue within TDeGCM~\cite{Kafker:2026} is to study collisions between all possible pairs of magic nuclei, starting with the lightest $^4$He and up to $^{208}$Pb, at various initial collision energies.  
In most cases, these simulations will be less computationally intensive than the $^{48}$Ca+$^{208}$Pb reaction, because they involve fewer particles, 
and the studies should also include all relevant impact parameters, beyond the grazing collisions studied in Ref.~\cite{Kafker:2026}. 
An especially appealing case is $^{208}$Pb+$^{208}$Pb. Although it would be the most computationally demanding, it could reveal many interesting 
aspects of CN emergence and lifetime. Although these studies will be computationally demanding, existing and upcoming supercomputers will usher 
in a new era in nonrelativistic nuclear collision theory and, hopefully, improve our understanding of how elements near the neutron drip line and 
perhaps whether superheavy elements beyond $Z=118$ are formed.  

{\it VII}) A CN state does not have a well-defined energy or quantum numbers, nor exact proton and neutron numbers, 
because some particles may be emitted during the collision at sufficiently large impact parameters, where a CN does not form. 
What are the distributions of the CN energy, quantum numbers, neutron number $N$, and proton number $Z$? Determining the CN spin and parity will require additional effort.

{\it VIII}) What are the possible decay channels of CN states with different energies, quantum numbers, and particle numbers? 
What are the total kinetic energies and intrinsic properties of the various primary decay fragments? 

{\it IX}) The most accurate description of the compound-nucleus survival probability, $W_{sur}(E^*,J)$ in Eq.~\eqref{eq:1}, 
may be obtained within the Hauser-Feshbach formalism~\cite{Hauser:1952,Matsuse:1997,Talou:2011,Becker:2013,Kawano:2016,Kawano:2021a,Henning:2026}.
Since there was no theoretical framework for the CN many-body wave function, such calculations use various mean field 
many-body wave functions and typically phenomenological optical potentials, and it is therefore unknown whether 
the complexity of the CN many-body wave function is important, in spite of the arguments presented by 
\textcite{Moldauer:1975} and claims by others that the calculations agree with observations. To remind the reader of an old saying 
attributed to von Neumann by Fermi in a discussion with Dyson in 1953~\cite{Dyson:2004}: 
``{\it With four parameters I can fit an elephant, and with five I can make him wiggle his trunk.}'', 
a feat which was proven correct not long ago~\cite{Mayer:2010}. ~\footnote{Dyson quotes Fermi saying to him: 
``{\it There are two ways of doing calculations in theoretical physics. One way, and this is 
the way I prefer, is to have a clear physical picture of the process that you are calculating. 
The other way is to have a precise and self-consistent mathematical formalism. You have neither.}''} 
Dyson countered that his theory matched Fermi's own data and stated that he had used four parameters. 
It is worth reading the article~\cite{Dyson:2004} to find out Dyson's final decision concerning that particular line of work.

{\it X)} In induced fission the formed CN nucleus often experiences multi-chance fission, when one or more neutrons are emitted before 
scission~\cite{Madland:2006,Lestone:2014}. Since nuclear fission proceeds through several stages pre-scission neutrons can be emitted in either the ground state 
well or in the first isomeric isomeric well and a transition CN stage can appear in either or both of these wells~\cite{Abdurrahman:2026a}. 
In case of induced fission it has not been established in which well a CN is formed and the CN evolution might prove to be unexpectedly 
more complex tan we can guess now. 

{\it  XI}) Does a similar object ever appear in other quantum systems? Chemical reactions provide some clues when one goes beyond 
the Born-Oppenheimer approximation~\cite{Tully:1990,Tully:1994,Pavosevic:2020,Tao:2021,Shayit:2025} and sometimes include stochastic mean-field fluctuations.  
which are always phenomenological. 

Another promising phenomenon to explore is quantum turbulence, predicted long ago by Feynman~\cite{Feynman:1955}, 
particularly in quantum fermionic systems~\cite{Bulgac:2011,Bulgac:2011s,Bulgac:2014,Bulgac:2019,Bulgac:2024}, by going beyond TDDFT 
approaches used so far and including mean field fluctuations, which are naturally included in  TDeGCM.

Another possible direction is to apply TDeGCM to Bose gases at finite temperature
{\it in lieu of} the phenomenological stochastic method introduced by \textcite{Griffin:2009}, 
which is similar to the method for fermions~\cite{Bulgac:2019d}. This extension will prove to be technically 
more involved since one has to evaluate permanents instead of determinants.

A quantum-microscopic description of the CN could and should answer many questions, including ones that have 
not yet been formulated. Only when at least some of the questions raised above have been answered and the results compared 
with experiment can we claim to have achieved a truly microscopic quantum theory of the CN, similarly  to what 
quantum mechanics did by explaining atomic spectral lines, which were discovered in the nineteenth century.  

Gaining insight into the complex microscopic structure of the CN will require coordinated and consistent efforts in several directions. 
The future of CN research and the effort to understand its nature no longer seem so uncertain, and many insights into its properties appear 
within reach in the coming years. The connections with classical and quantum turbulence, chemical reactions, Anderson localization, and 
likely other phenomena are unexpected and worth exploring. eGCM suggests that a carefully chosen, physics-inspired ansatz, 
or a many-body basis selected to minimize mathematical complexity, could significantly reduce the effort required to reach these 
goals~\footnote{Or in the wise words of  Hans Bethe: ``The method of successful approximations," also Fermi's preferred choice.}.

%\clearpage
%\newpage
%\mbox{~}
%\clearpage
%\newpage

\vspace{1 cm}
 
{\it Acknowledgments} \textemdash  I thank M. Kafker, P. G. Reinhard, I. Stetcu, I. Abdurrahman, 
G. A. Miller, L. G. Sobotka, T. Kawano, M. J. Savage, K. Hagino, K. Sekizawa and S. Reddy for their discussions and comments. 
This work was funded by the Department of Energy Office of Science, Grant No. DE-FG02-97ER41014, and by the Department of Energy, National Nuclear Security Administration, under Award No. DE-NA0004150, through the Center for Excellence in Nuclear Training and University-based Research (CENTAUR).

%
 % These are needed to avoid a babel error.
\providecommand{\selectlanguage}[1]{}
\renewcommand{\selectlanguage}[1]{}

\bibliography{local_fission_3R.bib}
%{\raggedright
%\includepdf[pages={7-8]{gcm+supplement.pdf}
%}

\end{document}